\documentclass{aastex631}
\usepackage{amsmath}
\usepackage{graphicx}
\usepackage{xcolor}
\usepackage{booktabs} 
\usepackage{multirow} 
\usepackage{placeins}
\newcommand{\kms}{\mathrm{km\,s^{-1}}}
\newcommand{\pc}{\mathrm{pc}}

\newcommand{\safegraphic}[2]{%
  \IfFileExists{#2}{\includegraphics[width=#1]{#2}}{%
    \fbox{\parbox[c][3cm][c]{#1}{\centering\footnotesize Missing figure:\\
    \texttt{\detokenize{#2}}}}}%
}

\begin{document}
\raggedbottom

\title{Outflow-Driven Cosmic-Ray Transport in the Massive-Star-Forming Complex G140}

\author[0009-0003-4873-6770]{Yuan Li}
\affiliation{Department of Astronomy, Tsinghua University, 30 Shuangqing Road, Beijing, 100084, PRC}
\affiliation{Tsung-Dao Lee Institute, Shanghai Jiao Tong University, Shanghai 201210, PRC}

\author[0000-0001-9745-5738]{Gwenael Giacinti}
\affiliation{Université Paris Cité, CNRS, AstroParticule et Cosmologie, Paris, F-75013, France}

\author[0000-0002-0197-470X]{Yang Su}
\affiliation{Purple Mountain Observatory $\&$ Key Laboratory of Radio Astronomy, Chinese Academy of Sciences, Nanjing 210023, PRC}
\affiliation{School of Astronomy and Space Science, University of Science and Technology of China, Hefei, Anhui 230026, PRC}

\author[0000-0003-0750-3543]{Xinyu Li}
\affiliation{Department of Astronomy, Tsinghua University, 30 Shuangqing Road, Beijing, 100084, PRC}

\author[0000-0003-3010-7661]{Di Li}
\affiliation{New Cornerstone Science Laboratory, Department of Astronomy, Tsinghua University, Beijing 100084, PRC}
\affiliation{National Astronomical Observatories, Chinese Academy of Sciences, Beijing 100101, PRC}

\email{yuanlndd@tsinghua.edu.cn}
\email{xinyuli@tsinghua.edu.cn}
\email{dili@tsinghua.edu.cn}

\begin{abstract}
How outflows driven by massive stars influence cosmic-ray (CR) transport in star-forming regions remains poorly understood. We investigate the GeV gamma-ray emission toward the G140 region using 17 years of Fermi-LAT data, together with molecular cloud and atomic gas surveys. The $\gamma$-ray emission is best described by two extended components, SrcA and SrcB, embedded in a complex distribution of molecular hydrogen and neutral hydrogen (H\,{\sc i}) gas. Position-velocity analysis reveals a roughly velocity-coherent H\,{\sc i} component near -15 to -10 $\kms$ along the direction connecting SrcB and SrcA, suggesting the presence of a possible gas channel. Motivated by this structure, we explore whether the two gamma-ray components can originate from a common CR population by considering two transport scenarios: isotropic diffusion alone and isotropic diffusion combined with advection from SrcB toward SrcA. We find that pure isotropic diffusion cannot simultaneously reproduce the observed spectra of both components, whereas the inclusion of advection substantially improves the joint fit. The best-fitting model yields an advection velocity of 20 $\kms$ and assigns more than $90\%$ of the total injected CR energy to the component transported toward SrcA. Our results suggest that outflows driven by massive stars may facilitate CR transport from dense star-forming environments into the surrounding lower-density interstellar medium.
\end{abstract}


\section{Introduction}\label{sec:intro}
Young massive star clusters (YSCs) embedded in massive star-forming regions (SFRs) have emerged as promising sites of Galactic cosmic-ray (CR) acceleration, alongside supernova remnants (SNRs). The discovery of extended GeV $\gamma$-ray emission from the Cygnus cocoon provided early
evidence for freshly accelerated CRs in an environment shaped by collective stellar feedback \citep{ackermann2011}. More recently, LHAASO detected a giant $\gamma$-ray bubble extending to PeV energies toward the same region \citep{2024SciBu..69..449L}. Extended $\gamma$-ray emission spatially coincident with SFRs has also
been reported in the vicinity of G213.0$-$0.6 and G172.8$+$1.5 \citep{2025ApJ...990....9L, 2026ApJ..1003..100L}. At lower energies, FAST observations of H\,{\sc i} narrow self-absorption (HINSA; \citealt{2003ApJ...585..823L}) in Orion suggest that star-forming activity can contribute to the local production of low-energy CRs
\citep{2026ApJ..1005L..71T}. Together, these observations highlight the potential role of massive star-forming regions in CR acceleration over
a broad range of energies. 

Beyond particle acceleration, collective stellar feedback may also play an important role in regulating CR transport in the surrounding interstellar medium (ISM). Recent $\gamma$-ray observations of Westerlund 1 revealed a possible particle-loaded outflow associated with an H\,{\sc i} cavity \citep{2025NatCo..1610820L}. Once accelerated, CRs can propagate through wind-blown bubbles and into the surrounding ISM through a combination of advection with the expanding plasma and diffusion in the turbulent magnetic field \citep{2014A&ARv..22...77B,2021MNRAS.504.6096M}. In models of YSCs, particles accelerated at the collective wind termination shock are transported downstream through the shocked wind region, where both plasma advection and spatial diffusion affect their distribution. For the parameters adopted for Cygnus OB2, \citet{2023MNRAS.523.4015B} found that the downstream transport of CR protons is dominated by advection and inelastic $pp$ losses at energies below approximately $50$ TeV, whereas diffusion becomes the dominant transport process at higher energies. This energy-dependent interplay can significantly shape both the spatial distribution of CRs within the bubble and the spectrum of particles escaping into the surrounding ISM. Observationally, distinguishing between diffusion and advection remains challenging. An instructive example is the pulsar wind nebula HESS J1825$-$137, where the energy-dependent TeV morphology disfavors pure diffusion and suggests a significant contribution from advective transport of relativistic electrons \citep{2019A&A...621A.116H}. However, for hadronic gamma-ray emission, spatial variations can arise from either an inhomogeneous CR distribution or a non-uniform distribution of target gas, making it difficult to establish whether an extended or asymmetric gamma-ray morphology reflects directed particle transport. Consequently, the relative contributions of diffusion and advection, particularly for hadronic CRs interacting with surrounding gas in massive SFRs, remain poorly constrained.

The G140 field is located in a complex region of the Galactic anticentre, characterized by extended ionized structures and intricate radio morphology. Around $l\simeq140^\circ$, several faint optical H\,{\sc ii} regions are distributed over a few degrees on the sky. \citet{2010A&A...515A..64G} identified three prominent nebulae, LBN 676, LBN 677 (Sh 2-202), and LBN 679 \citep{1965ApJS...12..163L}, and collectively referred to them as the ``Drumstick''. These regions exhibit distinct morphologies, ranging from the semi-ring-shaped LBN 676 to the elongated, bar-like LBN 679. Their radio continuum emission was identified as thermal in origin, while the polarization observations revealed substantial depolarization and Faraday-screen signatures, indicating a complex magneto-ionic environment. In particular, an extended polarization-angle structure was reported along the southern part of LBN 679 \citep{2010A&A...515A..64G}. A subsequent study \citet{2017MNRAS.467.4631H} also described LBN 679 as a prominent filament in total-intensity radio emission and reported distinct polarization properties across and around the H\,{\sc ii} region. The G140 field also lies within the broad sky area commonly referred to as the Fan Region \citep{1967MNRAS.136..347B}, a large-scale polarized synchrotron feature named after the fan-like distribution of polarization electric-field vectors observed at low radio frequencies \citep{1976A&AS...26..129B}. These observations highlight the complex radio morphology and magneto-ionic structures in the vicinity of G140, although the physical relationships among the individual features remain uncertain.

In this work, we investigate the GeV emission and interstellar gas environment of G140 using 17 years \textit{Fermi}-LAT observations, together with molecular and atomic gas data from the Milky Way Imaging Scroll Painting (MWISP\footnote{\url{http://english.dlh.pmo.cas.cn/ic/}}) and Canadian Galactic Plane Survey (CGPS\footnote{\url{https://www.cadc-ccda.hia-iha.nrc-cnrc.gc.ca/en/cgps/}}), respectively. We characterize the gamma-ray morphology and spectra, examine the gas distribution and kinematics, and estimate the effective target densities. We then investigate whether the emission from SrcA and SrcB can be explained with the same origins, considering pure isotropic diffusion and isotropic diffusion combined with advection.

\section{Gamma-ray Data and Source Properties}\label{sec:fermi}

\begin{figure*}[t]
\centering
\safegraphic{0.47\textwidth}{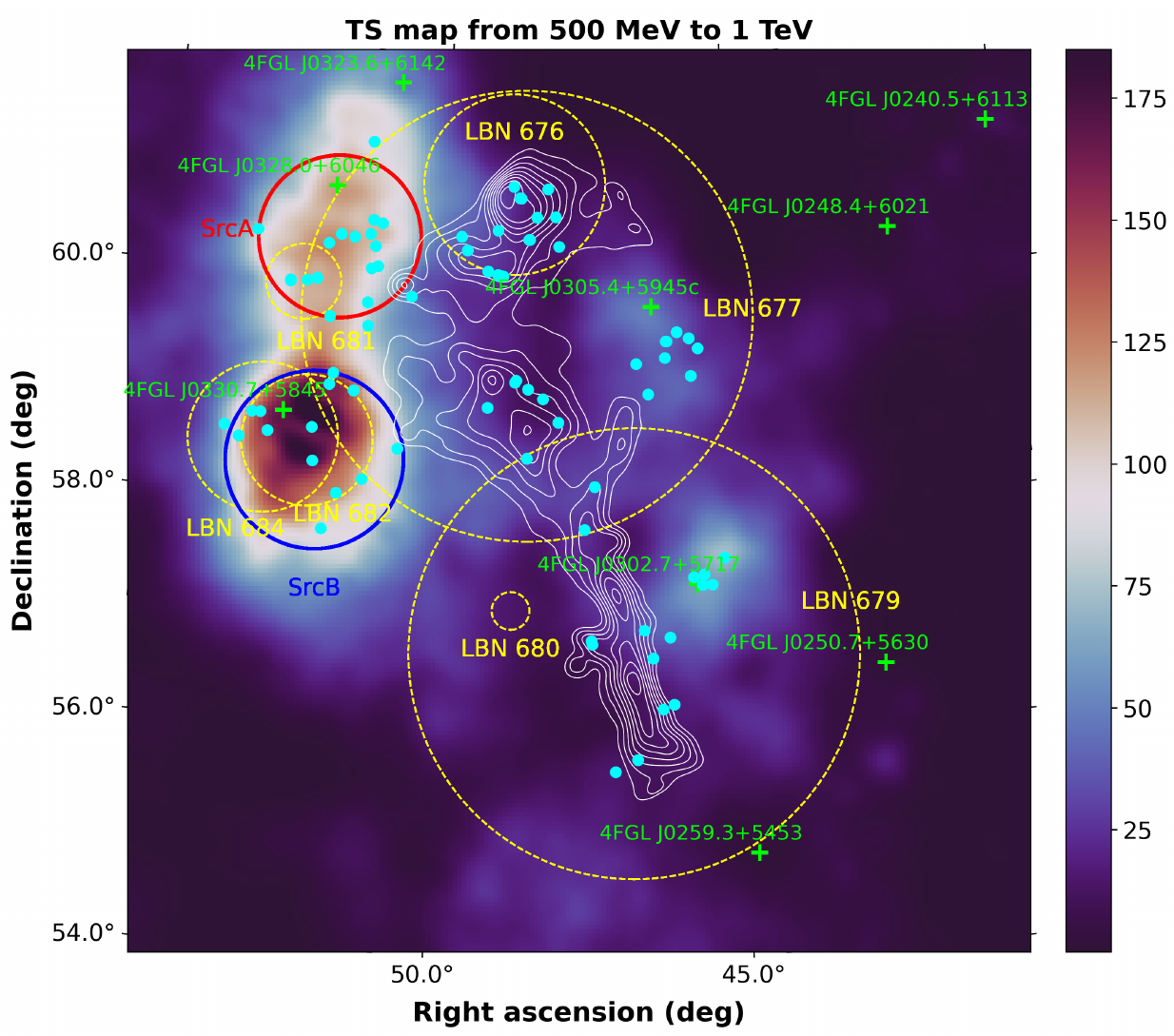}\hfill
\safegraphic{0.53\textwidth}{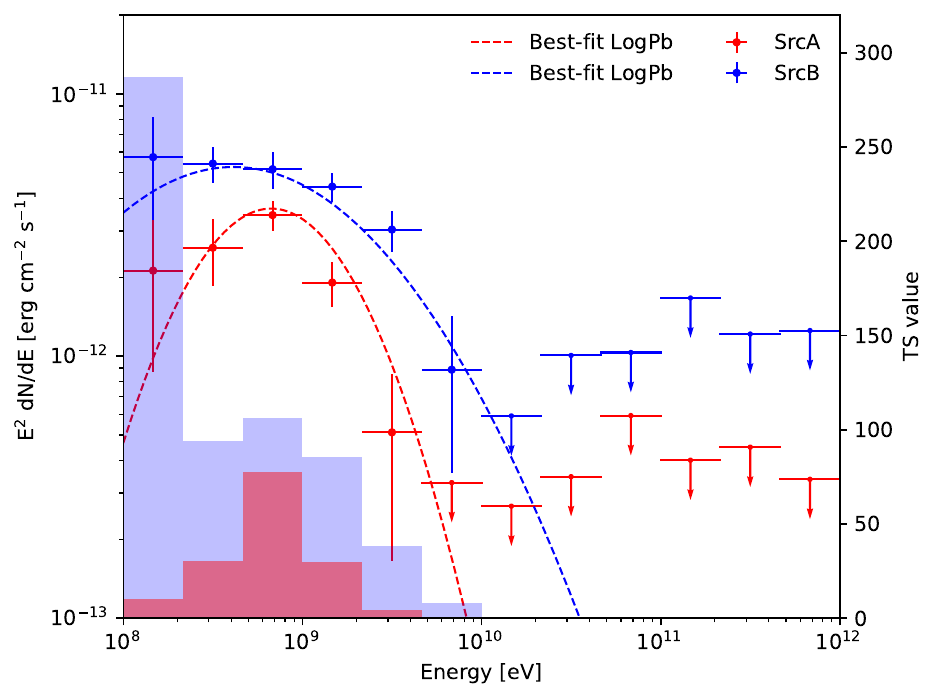}
\caption{\textit{Left:} \textit{Fermi}-LAT TS map of the G140 region in the energy range of 0.5-1000 GeV. Blue dots indicate OB-stars extracted from SIMBAD (\url{ http://simbad.u-strasbg.fr/simbad/sim-fbasic}) database. Yellow dashed circles mark the approximate extents of LBN nebulae \citep{1965ApJS...12..163L}. Green crosses denote sources listed in the 4FGL catalog \citep{Abdollahi2020a,2023arXiv230712546B}. White contours represent the radio emission structure reported by \citet{2010A&A...515A..64G}. \textit{Right:} Best-fitting gamma-ray spectra and spectral energy distributions of SrcA and SrcB, including statistical uncertainties and upper limits.}
\label{fig:fermi}
\end{figure*}

The details of the Fermi-LAT data selection and likelihood analysis are provided in Appendix~\ref{app:fermi}. To investigate the spatial distribution of the GeV emission, we generated a test statistic (TS) map above 500 MeV after removing four nearby 4FGL cataloged point sources (4FGL J0330.7+5845, 4FGL J0328.0+6046, 4FGL J0305.4+5945c, and 4FGL J0302.7+5717) from the source model to reveal the residual emission. As shown in the left panel of Figure~\ref{fig:fermi}, two prominent emission components and two fainter features are visible. The latter are associated with 4FGL J0305.4+5945c and 4FGL J0302.7+5717, and show no significant spatial extension in the extension tests. We therefore retain them as cataloged point sources without further spatial or spectral investigation. The two prominent components, hereafter SrcA and SrcB, are significantly extended, with extension test statistics (${\rm TS}_{\rm ext}$) of 57 and 162, respectively (see Appendix~\ref{app:fermi}). Among the spatial templates tested, a model consisting of two uniform disks yields the highest TS value and is adopted for the subsequent spectral analysis. The best-fit spatial parameters are summarized in Table~\ref{tab:A1}.

Using the adopted two-disk spatial model, we performed a spectral analysis of SrcA and SrcB over 0.1-1000 GeV with both power-law (PL) and log-parabola (LogPb) spectral models. The LogPb model is significantly preferred over the PL model for both sources, with curvature test statistics (${\rm TS}_{\rm curve}$) of 38 and 60 for SrcA and SrcB, respectively. The best-fit spectral parameters and integrated photon fluxes are listed in Table~\ref{tab:A2} in the Appendix. We constructed the spectral energy distributions (SEDs) of the two components by dividing the 0.1-1000 GeV energy range into 12 bins and performing independent likelihood fits in each bin. The corresponding TS values were evaluated for each energy bin. For bins with ${\rm TS}<5$, we derived 95\% confidence-level upper limits using the Bayesian method \citep{helene1983}. The resulting SEDs, together with the TS values for individual energy bins and the upper limits, are shown in the right panel of Figure~\ref{fig:fermi}.

\section{Gas survey}\label{sec:gas}

\begin{figure*}[t]
\centering
\safegraphic{0.48\textwidth}{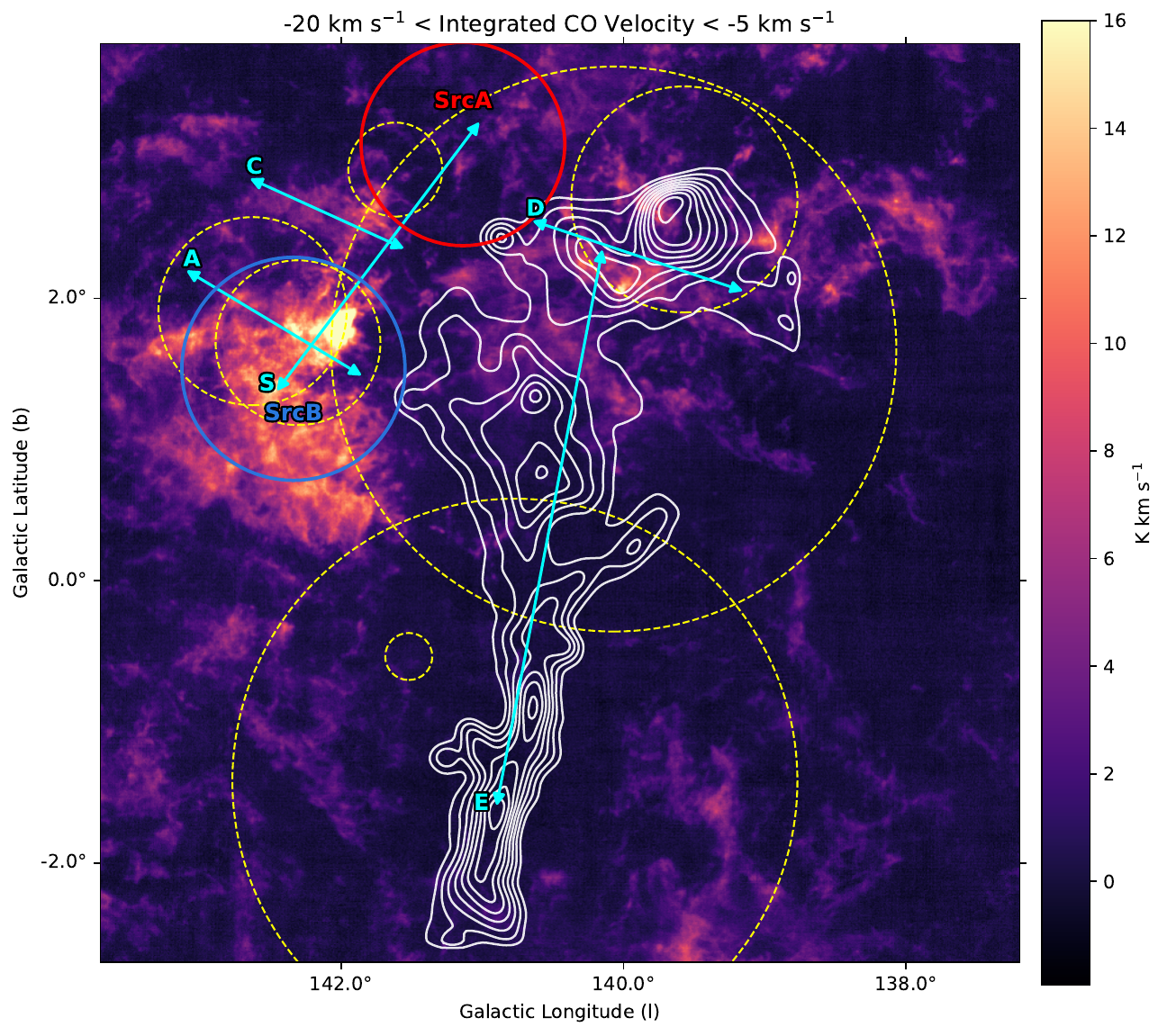}\hfill
\safegraphic{0.51\textwidth}{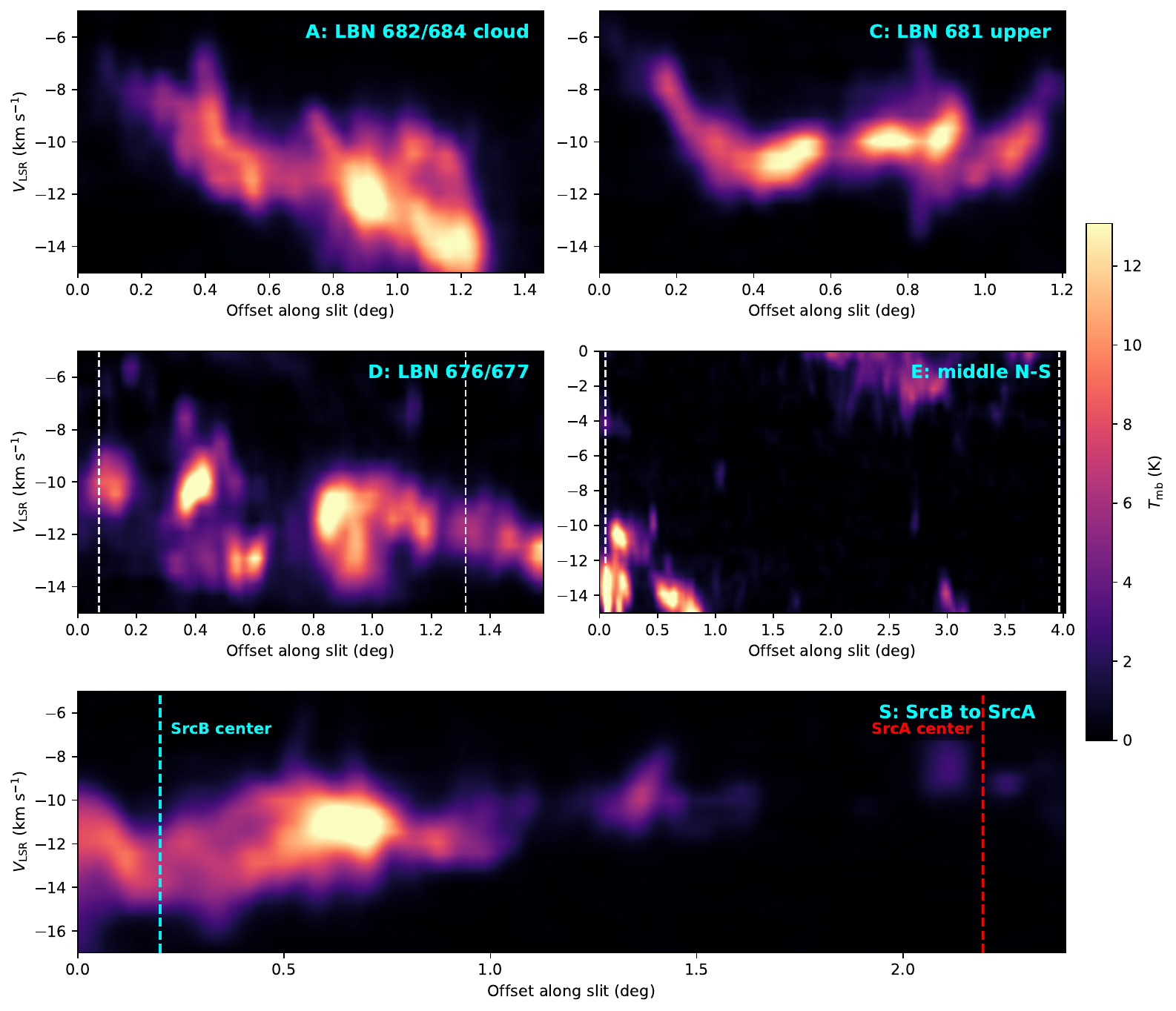}
\caption{Molecular cloud environment and its kinematic signatures. \textit{Left:} Velocity-integrated CO emission over $-20$ to $-5\,\kms$. \textit{Right:} CO PV diagrams along the selected cuts. The white vertical dashed lines in panels \(D\) and \(E\) mark the first and last intersections of each slit with the radio contours shown in the left panel.}\label{fig:co}
\end{figure*}

\begin{figure*}[t]
\centering
\safegraphic{0.48\textwidth}{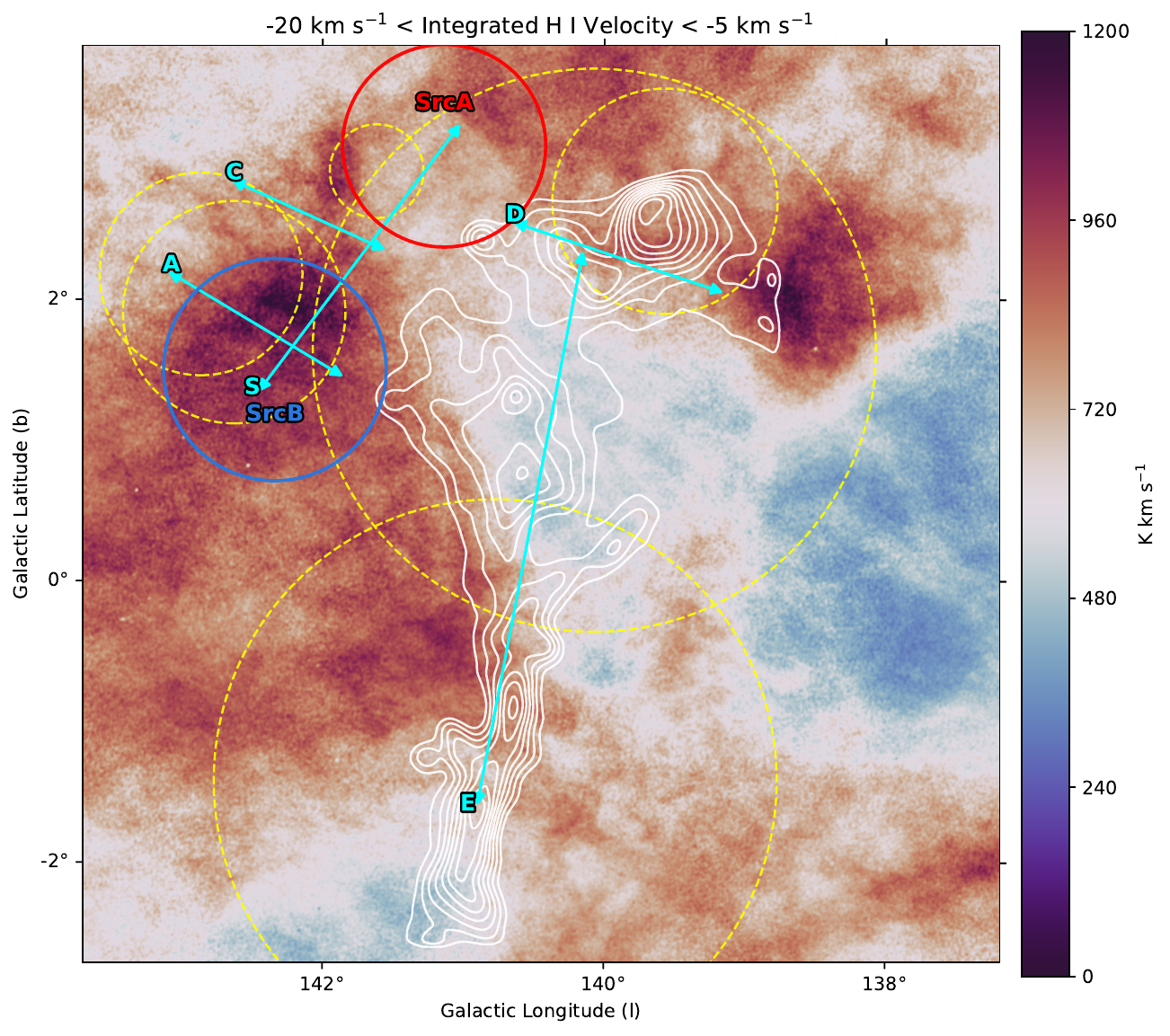}\hfill
\safegraphic{0.51\textwidth}{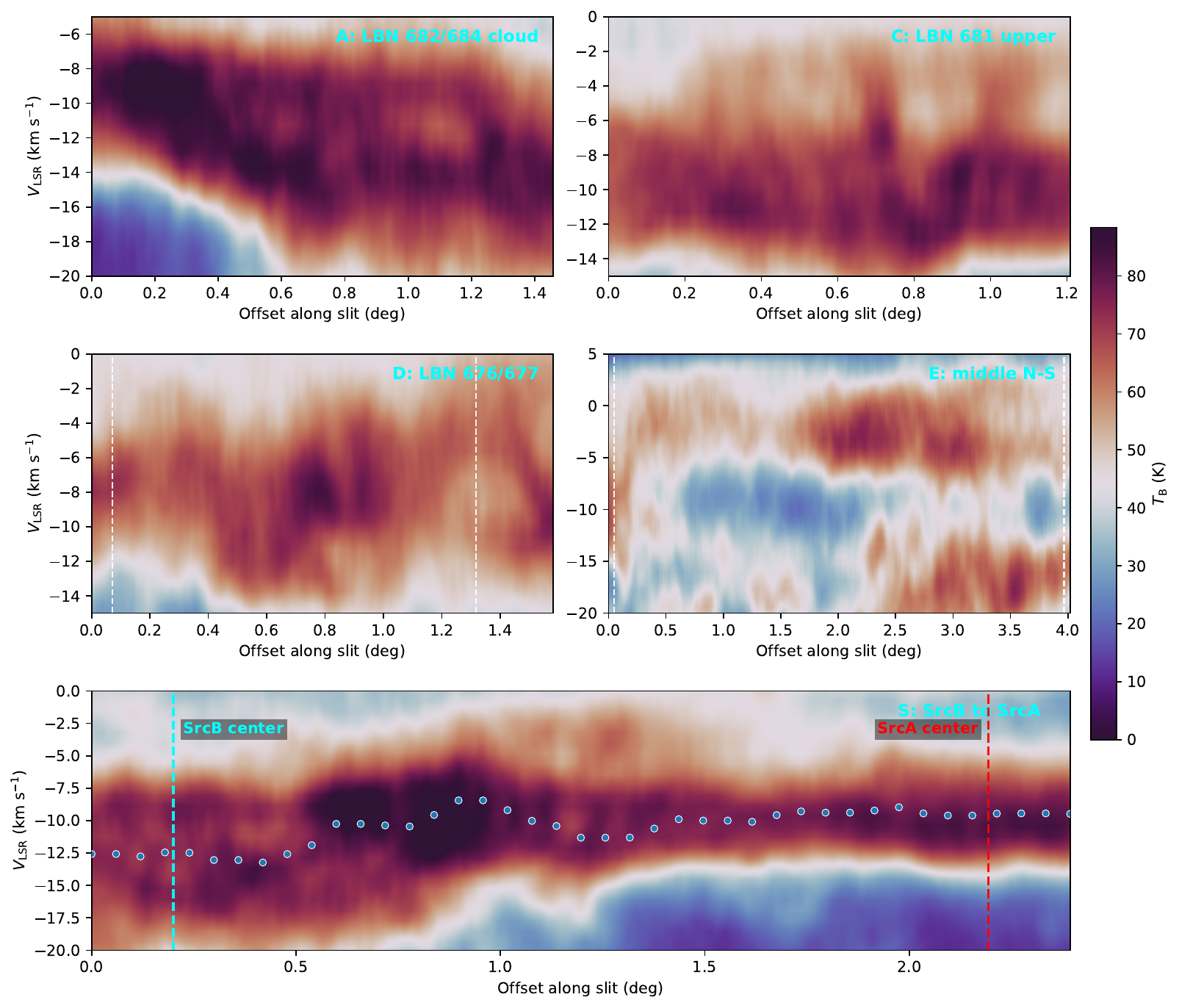}
\caption{Neutral hydrogen distribution and its kinematic signatures. \textit{Left:} CGPS H\,{\sc i} emission integrated from $-20$ to $-5\,\kms$. \textit{Right:} H\,{\sc i} PV diagrams along the same five slits as in Figure~\ref{fig:co}. In the bottom panel, the blue dots
indicate the centroid velocities of the Gaussian component
near $-10\,\kms$ obtained through spatially regularized
Gaussian decomposition. The cyan and red dashed lines mark the projected centers of SrcB and SrcA, respectively.}
\label{fig:hi}
\end{figure*}

To investigate the interstellar gas environment of G140, we use the $^{12}$CO($J=1-0$) data from the Milky Way Imaging Scroll Painting survey (MWISP; \citealt{2019ApJS..240....9S}) and the 21\,cm H\,{\sc i} data from the Canadian Galactic Plane Survey (CGPS; \citealt{taylor2003}), combining the MW1 and MW2 fields. For the integrated intensity maps, we adopt the velocity interval from $-20$ to $-5\,\kms$, which encompasses the prominent molecular and atomic gas emission in this region. We estimate the molecular hydrogen column density using the standard CO-to-H$_2$ conversion factor,
$X_{\rm CO}=2\times10^{20}\,\mathrm{cm^{-2}(K\,km\,s^{-1})^{-1}}$\citep{bolatto2013}, such that $N_{\rm H_2}=X_{\rm CO}W_{\rm CO}$, where $W_{\rm CO}=\int T_{\rm mb}(v)\,dv$ is the velocity-integrated CO intensity and $T_{\rm mb}$ is the main-beam brightness temperature. The molecular gas mass is then calculated as
\begin{equation}
M_{\rm mol}=\mu m_{\rm H}d^2\Delta\Omega_{\rm px}
X_{\rm CO}\sum_{\rm px}W_{\rm CO},
\label{eq:massco}
\end{equation}
where $\mu=2.8$ is the mean molecular weight per H$_2$ molecule including helium, $m_{\rm H}$ is the hydrogen
atom mass, $d$ is the adopted distance, and $\Delta\Omega_{\rm px}$ is the solid angle subtended by each pixel. The summation is performed over the corresponding source region. 

For the atomic hydrogen, we account for the finite optical depth of the H\,{\sc i} emission by adopting a uniform spin temperature $T_s$:
\begin{equation}
N_{\rm HI}=
-C_iT_s\int_{v_1}^{v_2}
\ln\left[
1-\frac{T_{\rm B}}
{T_s-T_{\rm bg}}
\right]{\rm d}v,
\label{eq:nhi}
\end{equation}
where $T_{\rm B}$ is the H\,{\sc i} brightness temperature, $T_{\rm bg}=2.66\,\mathrm{K}$ is the background brightness temperature, and $C_i=1.83\times10^{18}\,\mathrm{cm^{-2}\,K^{-1}(km\,s^{-1})^{-1}}$ \citep{aharonian2019}. We adopt a fiducial spin temperature of $T_s=250\,\mathrm{K}$ and examine alternative values to assess the systematic uncertainties associated with this assumption. Following \citet{aharonian2019}, brightness temperatures exceeding $T_s-5\,\mathrm{K}$ are truncated at this value.

The CO map reveals a structured and clumpy molecular-gas distribution, with prominent emission around SrcB and additional molecular structures toward the surrounding radio filaments. To examine the spatial and kinematic relationships between the molecular gas and the radio structures, we selected five slits ($A$, $C$, $D$, $E$, and $S$) as indicated in Figure~\ref{fig:co}. Slits \(A\) and \(C\) probe the molecular gas toward LBN 682/684 and LBN 681, respectively, while slits \(D\) and \(E\) sample the northern and central portions of the G140 radio structure. Slit \(S\) connects the centers of SrcB and SrcA. For slits \(D\) and \(E\), we mark the first and last intersections with the radio contours in the corresponding PV diagrams to facilitate a comparison between the gas distribution and the radio morphology. The corresponding position-velocity (PV) diagrams are presented in the right panels of Figure~\ref{fig:co}. In particular, the slit $E$ shows a clear interruption in the CO emission, while the slit $S$ is dominated by molecular emission toward SrcB, which becomes substantially weaker toward SrcA.

In contrast, the H\,{\sc i} integrated-intensity map reveals
a more extended and diffuse atomic-gas distribution (left
panel of Figure~\ref{fig:hi}). The H\,{\sc i} PV diagrams
show emission over a broad range of velocities, with a
particularly extended feature around $-15$ to $-10\,\kms$
along slit $S$. To further investigate its velocity structure, we performed a spatially regularized Gaussian decomposition of the H\,{\sc i} data cube, following the general approach of ROHSA \citep{Marchal2019}. We jointly fitted the spatially binned spectra over $-40$ to $+15\,\kms$ using five Gaussian
components,
\begin{equation}
T_{\rm B}(v)=\sum_{k=1}^{5}A_k
\exp\left[-\frac{(v-v_k)^2}{2\sigma_k^2}\right],
\label{eq:gauss}
\end{equation}
where $A_k$, $v_k$, and $\sigma_k$ denote the peak brightness
temperature, centroid velocity, and velocity dispersion of
the $k$-th Gaussian component, respectively. The blue dots in Figure~\ref{fig:hi} indicate the centroid
velocities of the component near $-10\,\kms$, with
a peak brightness threshold of 3 $\sigma_{\rm rms}$.
Along slit $S$, the centroid velocity varies from approximately
$-13\,\kms$ toward SrcB to $-10\,\kms$ toward SrcA with
moderate local fluctuations. The extended emission in the
PV diagram suggests a possible kinematic connection between
the two regions.

To estimate the total gas density in each $\gamma$-ray source region, we convert integrated line intensities into hydrogen columns, $N_{\rm H} = N_{\rm HI}+2N_{\rm H_2}$. For each region, we integrate the column density across its projected gamma-ray aperture, the average density by assuming a uniform spherical gas target of radius $R_i=d\theta_i$: $\bar n_{{\rm H},i}=\pi R_i^2\langle N_{\rm H}\rangle_i/(4\pi R_i^3/3)$. Then we adopt a kinematic distance of $d=1.2\,\mathrm{kpc}$, estimated from the representative LSR velocity of the molecular gas ($V_{\rm {LSR}} \sim-15\,\kms$) using the Galactic rotation model of \citet{2014ApJ...783..130R}. Then the spherical radii of SrcA and SrcB are approximately $15.1$ and $16.5\,\pc$, respectively. The resulting mean hydrogen number densities are $\bar n_{\rm H,A}\simeq24\,\mathrm{cm^{-3}}$ and $\bar n_{\rm H,B}\simeq190\,\mathrm{cm^{-3}}$. The corresponding total gas masses within the SrcA and SrcB apertures are approximately \(8.4\times10^3\,M_\odot\) and \(8.9\times10^4\,M_\odot\), respectively.

\section{Cosmic-ray transport along the gas channel}\label{sec:model}

\begin{figure}[t]
\centering
\safegraphic{0.45\textwidth}{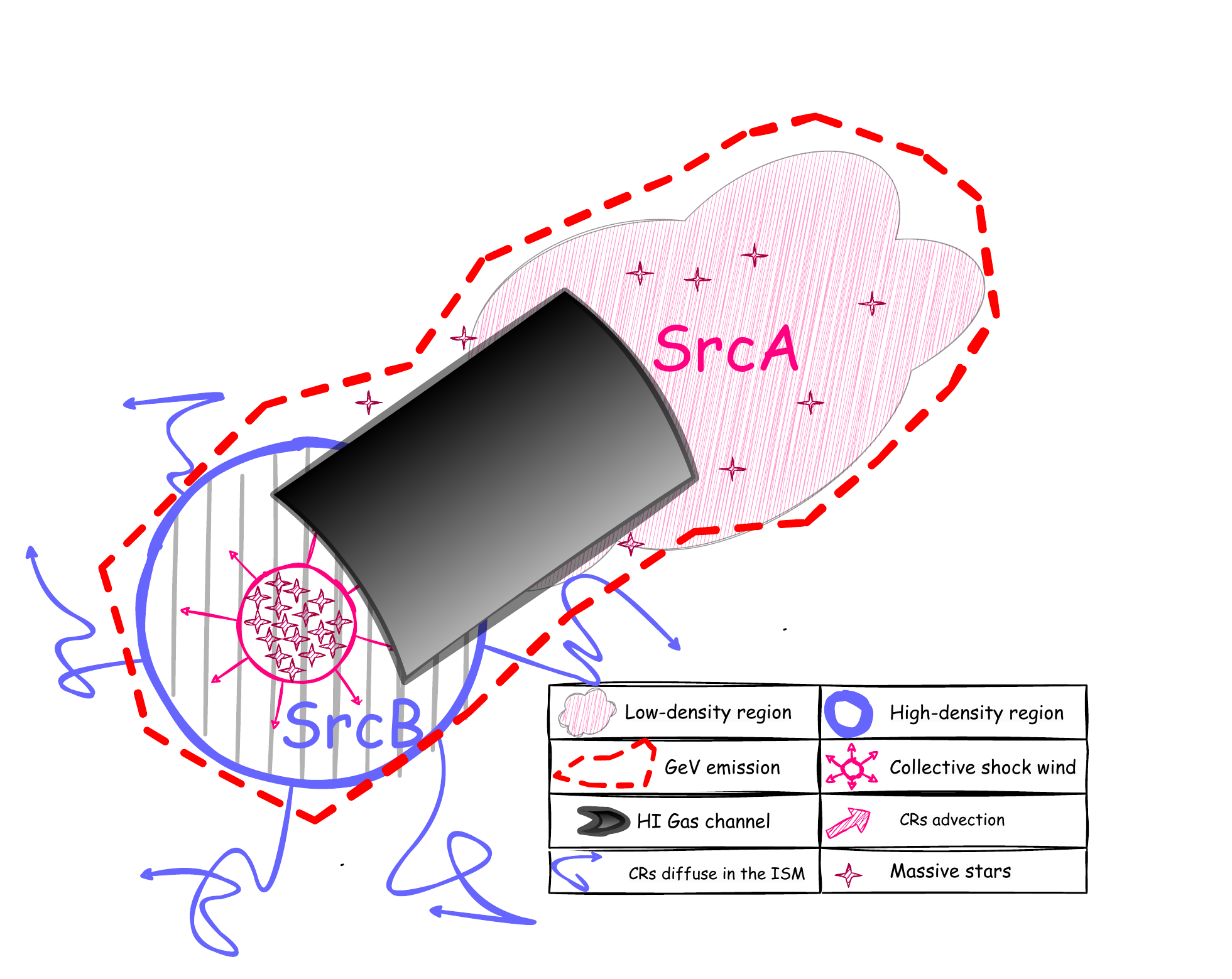}\\
\caption{Schematic illustration of the proposed CR transport scenario in the G140 region. The collective massive-star population provides a common CR energy budget, with the effective CR injection site approximated near SrcB. A fraction of the injected CR energy remains around SrcB, while the remaining component propagates toward SrcA through diffusion and advection along the candidate H\,{\sc i} gas channel.}
\label{fig:outflow}
\end{figure}

Motivated by the spatial and kinematic correspondence between the two gamma-ray sources and gas distribution, we consider a common-injection scenario in which CRs are accelerated near SrcB and propagate toward SrcA through H\,{\sc i} gas channel. We investigate the combined effects of isotropic diffusion and advection along the projected SrcB-SrcA direction. The assumed transport geometry is illustrated schematically in Figure~\ref{fig:outflow}. The spatial coincidence of SrcB with the surrounding gas and several OB stars motivate us to consider the massive-star population in the vicinity of G140 as the putative CRs accelerator. Accordingly, we assume continuous proton injection with a power-law spectrum $Q(E)=Q_0\left({E}/{E_0}\right)^{-p}$, over the energy range of $1\,\mathrm{GeV}$-$3\,\mathrm{PeV}$, where $Q_0$ is the injection normalization. We adopt an injection index of $p=2$, representative of diffusive shock acceleration \citep{malkov2001}, and an injection duration of $t_{\rm inj}=4\,\mathrm{Myr}$, comparable to the typical ages of young massive stellar clusters \citep{2019NatAs...3..561A}. The total injected CR energy is therefore $W_{\rm inj}=t_{\rm inj}\int_{E_{\min}}^{E_{\max}} E Q(E)\,\mathrm{d}E$. The injection rate is assumed to remain constant throughout $t_{\rm inj}$. We place the accelerator at the center of a spherical region representing SrcB, and introduce a second spherical target region at a distance $r_{\rm A}$ toward SrcA. The projected separation between the two regions is approximately $42\,\pc$, thus we adopt $r_{\rm A}=50\,\pc$ as an illustrative three-dimensional separation, allowing for a possible offset along the line of sight. Denoting the CR proton number density per unit energy by $n_p(E,\boldsymbol r,t)$, we consider the transport equation \citep{2007ARNPS..57..285S}:
\begin{equation}
\frac{\partial n_p}{\partial t}=
\boldsymbol\nabla\cdot(\mathbf D\boldsymbol\nabla n_p)
-\boldsymbol v_{\rm adv}\cdot\boldsymbol\nabla n_p
+Q(E)\delta^3(\boldsymbol r),
\label{eq:transport}
\end{equation}
where $\mathbf D$ and $\boldsymbol v_{\rm adv}$ are the spatial diffusion tensor and bulk advection velocity, respectively. We assume spatially uniform transport coefficients and neglect proton energy losses in this simplified treatment. We evaluate the particle distribution at $t=t_{\rm inj}$, corresponding to the end of the continuous injection period.

\subsection{Pure diffusion scenario}\label{sec:dif}
For the pure diffusion scenario ($\boldsymbol v_{\rm adv}=0$), we adopt $\mathbf D=\rm{D(E)}\mathbf I$, where \(\mathbf I\) is the three-dimensional identity tensor, and the energy-dependent diffusion coefficient is parameterized as $\rm{D(E)=\chi D_0\left({E}/{E_0}\right)^\delta}$, with $\rm{D_0}=10^{28}\,\mathrm{cm^2\,s^{-1}}$ at $E_0=10\,\mathrm{GeV}$ \citep{2013A&ARv..21...70B}. Here, $\chi$ represents the normalization relative to the reference Galactic diffusion coefficient, and we adopt $\delta=1$, corresponding to a Bohm-like energy dependence \citep{1949bohm}. For continuous point-source injection, the finite-age solution at a distance $r>0$ is
\begin{equation}
n_p(E,r,t)=\frac{Q(E)}{4\pi D(E)r}
\operatorname{erfc}\left[\frac{r}{\sqrt{4D(E)t}}\right].
\label{eq:erfc}
\end{equation}

Using this solution, we calculate the CR distributions in the two target regions and derive their corresponding hadronic $\gamma$-ray spectra, as shown in left panel of Figure~\ref{fig:model}. We find that pure isotropic diffusion cannot simultaneously reproduce the observed spectra of SrcA and SrcB. In particular, the diffusion coefficient favored by SrcB substantially underpredicts the emission from SrcA. This discrepancy is partly attributable to the lower effective gas density and mass in SrcA, which provide fewer target nucleons for hadronic interactions. Reproducing the SrcA emission independently would therefore require a substantially larger diffusion coefficient, inconsistent with the common transport prescription adopted for the two regions. Moreover, such rapid diffusion is difficult to reconcile with the growing observational evidence for suppressed CR diffusion around particle accelerators, including SNR–molecular cloud systems \citep{2024A&A...689A.257L,2023ApJ...953..100L,2023ApJ...945...21L}, massive-star environments (the Cygnus cocoon; \citealt{2023A&A...671A..47A}), and pulsar halos (Geminga and Monogem; \citealt{2017Sci...358..911A}). Although the degree of suppression depends on the source environment and local transport conditions, these observations disfavor rapid diffusion as the sole mechanism for transporting CRs toward SrcA.

\subsection{Isotropic diffusion plus advection scenario}\label{sec:adv}
In the diffusion approximation, CRs are approximately isotropized in the frame of the magnetic scattering centers. Consequently, the bulk motion of the magnetized plasma, together with the propagation of magnetic fluctuations, can introduce an advective component into CR transport \citep{1975MNRAS.172..557S}. Here, we introduce a constant advection velocity $\boldsymbol{v}_{\rm adv}$ directed from SrcB toward SrcA. For protons injected a time $\tau$ ago, the three-dimensional Green's function describing isotropic diffusion with constant advection is given by

\begin{equation}
G_{\rm adv}(\boldsymbol{r},\tau,E,\boldsymbol{v}_{\rm adv})
=
\frac{1}{[4\pi D(E)\tau]^{3/2}}
\exp\left[
-\frac{|\boldsymbol{r}
-\boldsymbol{v}_{\rm adv}\tau|^2}
{4D(E)\tau}
\right].
\label{eq:greenadv}
\end{equation}

To describe the relative CR contributions to the two $\gamma$-ray emitting regions, we introduce an energy-partition parameter:
\begin{equation}
Q_i(E)=f_i Q_{\rm tot}(E),\qquad i=\mathrm{A,B},
\end{equation}
where $f_{\rm B}=a_{\rm B}$ and $f_{\rm A}=1-a_{\rm B}$. Thus $a_{\rm B}$ represents the fraction of the total injected CR energy assigned to the component retained near SrcB, while the remaining fraction is assigned to the component transported toward SrcA. We assume that the SrcB-associated component undergoes isotropic diffusion without bulk advection, whereas the component transported toward SrcA experiences a constant drift velocity. Accordingly, we define $\boldsymbol{v}_{\rm B}=0$ and $\boldsymbol{v}_{\rm A}=\boldsymbol{v}_{\rm adv}$. The proton spectra integrated over the two target volumes are then given by:

\begin{equation}
\frac{dN_{p,i}}{dE}
=
f_i Q_{\rm tot}(E)
\int_0^{t_{\rm inj}}d\tau
\int_{V_i}
G_{\rm adv}(\boldsymbol{r},\tau,E,\boldsymbol{v}_i)
\,d^3r,
\label{eq:np_adv}
\end{equation}
where $V_i$ denotes the spherical target volume adopted for region $i$ in Section~\ref{sec:gas}, and the integration over $\tau$ accounts for continuous injection over $t_{\rm inj}$.

\subsection{Hadronic emission and model comparison}\label{sec:gamma}
\begin{figure*}[t]
\centering
\safegraphic{0.8\textwidth}{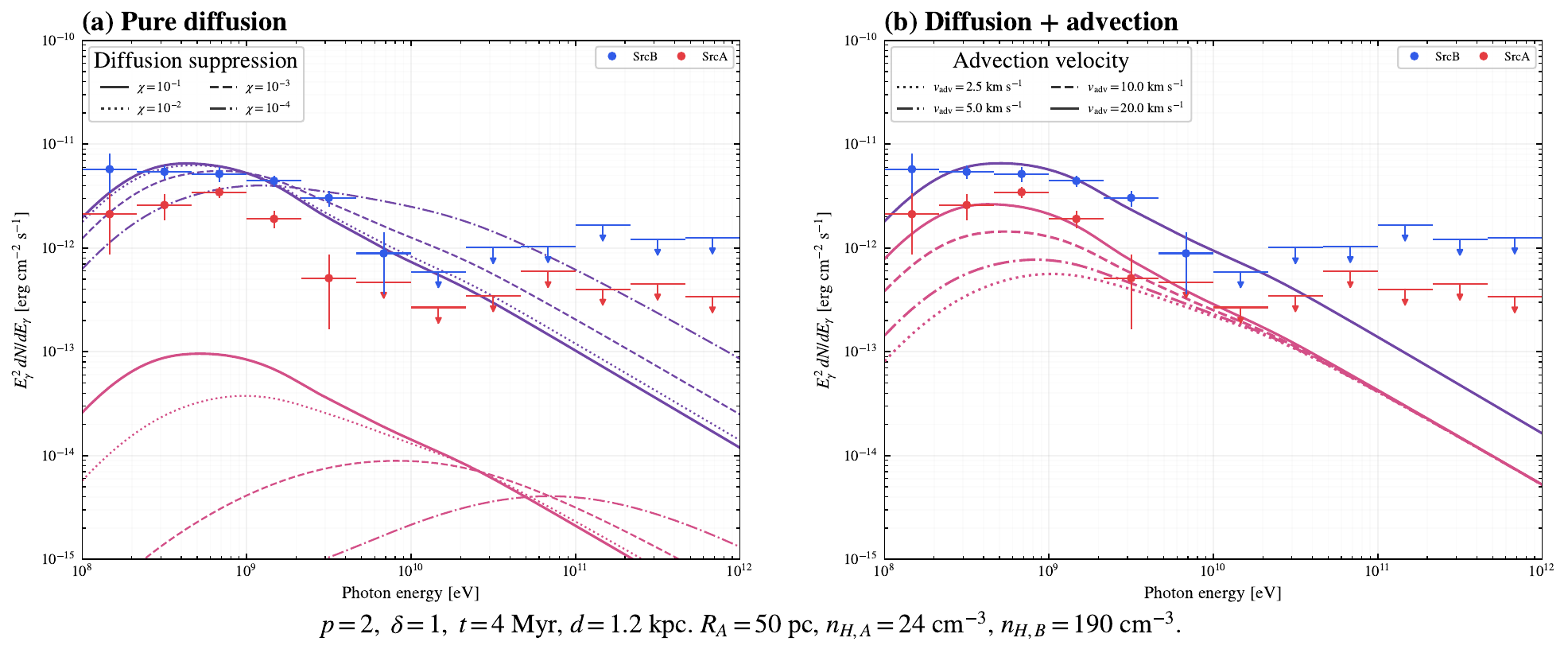}

\caption{Joint hadronic modeling of the SrcA and SrcB SEDs. \textit{(a)} Pure isotropic-diffusion predictions for four diffusion suppression factors, $\chi=10^{-1},10^{-2},10^{-3},10^{-4}$, with different line styles indicating the corresponding $\chi$ values. \textit{(b)} Isotropic diffusion plus advection, with the best-fitting diffusion suppression factor $\chi=5.62\times10^{-3}$ and energy-partition parameter $a_{\rm B}=0.06$. The remaining model parameters are listed at the bottom of the figure.}
\label{fig:model}
\end{figure*}

For each target, we calculate the gamma-ray emission produced by inelastic proton-proton interactions followed by neutral-pion decay, using the volume-integrated proton distribution and the effective hydrogen density $\bar n_{{\rm H},i}$ \citep{kafexhiu2014,zabalza2015}. Both targets are placed at the same adopted distance $d$, and the overall spectral normalization is determined by the total injected CR energy $W_{\rm tot}$. Throughout the fitting procedure, we fix $p=2$, $\delta=1$, and $t_{\rm inj}=4\,\mathrm{Myr}$, as well as the adopted distance, target radii, and gas densities. We evaluate the joint fit using an exploratory Gaussian-error approximation $\chi^2_{\rm joint}=\sum_{i\in\{A,B\}}\sum_j
 \left[({F_{ij}^{\rm obs}-F_{ij}^{\rm model}})/{\sigma_{ij}}\right]^2$, where $F_{ij}^{\rm obs}$ and $F_{ij}^{\rm model}$ denote the observed and predicted energy fluxes in the $j$-th energy bin of region $i$, respectively, and $\sigma_{ij}$ is the corresponding observational uncertainty. For pure diffusion, we scan the diffusion suppression factor $\chi$, whereas for diffusion plus advection, we additionally vary $v_{\rm adv}$ and $a_{\rm B}$. At each grid point, the common normalization $W_{\rm tot}$ is determined analytically. The best-fitting diffusion-plus-advection model yields $\chi=5.62\times10^{-3}$, $v_{\rm adv}=20\,\kms$, and $a_{\rm B}=0.0627$. To illustrate the effect of advection velocity on the $\gamma$-ray spectra in Figure~\ref{fig:model}(b), we fix $\chi$ and $a_{\rm B}$ at their best-fit values and vary only $v_{\rm adv}$. The normalization is determined from the $20\,\kms$ reference model and kept fixed for all velocity curves.

\section{Discussion and Conclusions}\label{sec:discussion}

The joint modeling results indicate that, within our adopted common-injection framework, isotropic diffusion alone cannot simultaneously reproduce the gamma-ray emission from SrcA and SrcB. This is particularly important given their substantially different effective target gas densities: the lower density in SrcA requires a higher CR proton density to account for its observed emission. Although increasing the diffusion coefficient can enhance the CR population reaching SrcA, the value required to reproduce its spectrum is inconsistent with that favored by SrcB. In contrast, the inclusion of advection substantially improves the joint fit. The best-fitting energy partition assigns approximately $6.3\%$ of the total injected CR energy to the component retained near SrcB, while the remaining $93.7\%$ is assigned to the component transported toward SrcA. For the adopted three-dimensional separation of $50\,\pc$ and best-fitting advection velocity of $20\,\kms$, the characteristic advection time is approximately $2.4\,\mathrm{Myr}$, comparable to the assumed injection duration of $4\,\mathrm{Myr}$. The relative importance of advection and diffusion can be quantified using the dimensionless ratio $v_{\rm adv}L/D(E_p)$ \citep{2016MNRAS.460.4135P}, where $L=50\,\pc$ is the adopted separation between the CR injection site and SrcA. This ratio decreases from approximately 5.5 at $E_p=10\,\mathrm{GeV}$ to 0.55 at $E_p=100\,\mathrm{GeV}$, indicating that advection is more effective at lower energies, whereas diffusion becomes increasingly important at higher energies. This trend is consistent with our model predictions, in which the low-energy emission from SrcA is primarily associated with the advected CR component.

Such directed transport may arise from massive-star feedback in an inhomogeneous interstellar medium. Three-dimensional hydrodynamical simulations have shown that collective stellar winds can break out of dense molecular environments through low-density channels, producing asymmetric outflows and entraining surrounding material \citep{2013MNRAS.431.1337R}. A similar phenomenon is described by the classical champagne-flow model of H\,{\sc ii} regions, in which overpressured ionized gas expands from dense molecular environments into lower-density surroundings \citep{1979A&A....71...59T,1979ApJ...233...85B}. These processes provide a possible physical basis for large-scale bulk motions in massive-star-forming environments. In such flows, CRs can be transported together with the magnetized plasma through bulk advection while simultaneously undergoing spatial diffusion, as investigated in models of collective stellar winds \citep{2023MNRAS.523.4015B,2021LRCA....7....2H}.

In the G140 region, the massive-star population around SrcB provides a potential source of mechanical feedback. The H\,{\sc i} PV diagram along the slit $S$ reveals a candidate velocity-coherent component extending over much of the projected SrcB-SrcA direction, whereas the CO emission does not show an equally continuous molecular structure. This suggests a possible extended atomic-gas structure between the two regions, although its three-dimensional geometry remains uncertain. Together with the $\gamma$-ray modeling results, these observations motivate a scenario in which feedback from massive stars near SrcB drives large-scale plasma motions, potentially facilitating CR transport toward SrcA along the candidate gas channel. We further examine whether the required CR energy is compatible with the mechanical energy available from massive-star populations. The best-fitting model requires a total injected CR energy of $W_{\rm tot}=7.33\times10^{49}\,\mathrm{erg}$. Assuming a CR acceleration efficiency of $10\%$, the corresponding cumulative mechanical energy is approximately $7.3\times10^{50}\,\mathrm{erg}$, equivalent to an average mechanical power of $\sim5.8\times10^{36}\,\mathrm{erg\,s^{-1}}$ over $4\,\mathrm{Myr}$. For comparison, the young massive cluster RCW\,38, hosting approximately 30 OB-star candidates, has an estimated stellar-wind mechanical power of $L_{\rm w}\simeq8\times10^{36}\,\mathrm{erg\,s^{-1}}$ \citep{2024ApJ...976...98P}. A comparable wind power of $\sim10^{37}\,\mathrm{erg\,s^{-1}}$ has been estimated for the W3 complex, which also exhibits extended GeV $\gamma$-ray emission \citep{2024MNRAS.532.2006W}. These comparisons suggest that the mechanical power required in G140 is energetically plausible for a massive-star-forming environment.

\section{Conclusions}\label{sec:conclusions}

In this work, we investigated CR transport in the G140
massive star-forming complex using \textit{Fermi}-LAT
observations and complementary CO and H\,{\sc i} data.
Our main results are summarized as follows.

\begin{enumerate}

\item We identified two extended GeV $\gamma$-ray sources,
SrcA and SrcB, associated with regions of substantially
different mean gas densities of approximately $24$ and
$190\,\mathrm{cm^{-3}}$, respectively. The H\,{\sc i} PV
diagram reveals a relatively coherent velocity structure
along the projected SrcB-SrcA direction, suggesting a
possible kinematic connection between the two regions.

\item Assuming a common CR origin, isotropic diffusion alone fails to reproduce the observed
$\gamma$-ray spectra of both sources simultaneously.
Including advection substantially improves the joint fit,
with a best-fit advection velocity of $20\,\kms$ and a
diffusion suppression factor of $\chi=5.62\times10^{-3}$.

\item The inferred total CR energy of
$7.33\times10^{49}\,\mathrm{erg}$ requires an average
mechanical power of approximately
$5.8\times10^{36}\,\mathrm{erg\,s^{-1}}$, assuming a CR
acceleration efficiency of $10\%$ over $4\,\mathrm{Myr}$.
This value is comparable to the stellar-wind power
estimated for other massive star-forming regions.

\end{enumerate}

Our results suggest that outflows driven by massive stars may facilitate CR transport along gas channels from dense star-forming environments into the surrounding lower-density interstellar medium. Such advective transport may play an important role in shaping the diffuse $\gamma$-ray emission around massive star-forming regions.

\begin{acknowledgments}
This work is supported by the National Natural Science Foundation of China under the grants No. 12393853 and 12350610239. Yuan Li is supported by Tsinghua Shuimu Scholar program. We would like to thank Delia's invaluable discussions. This research made use of the data from the Milky Way Imaging Scroll Painting (MWISP) project, which is a multi-line survey in 12CO/13CO/C18O along the northern galactic plane with PMO-13.7m telescope. We are grateful to all the members of the MWISP working group, particularly the staff members at PMO-13.7m telescope, for their long-term support. MWISP was sponsored by National Key R$\&$D Program of China with grants 2023YFA1608000 $\&$ 2017YFA0402701 and by CAS Key Research Program of Frontier Sciences with grant QYZDJ-SSW-SLH047.
\end{acknowledgments}

\clearpage
\appendix
\section{Detailed Fermi-LAT Analysis results}
\label{app:fermi}
\FloatBarrier
We analyzed 17 years of \textit{Fermi}-LAT Pass 8 data collected from 2008 August 4 to 2025 August 4 (MET 239557418-775958405). Photon events energies between 100 MeV and 1 TeV were selected. The analysis was performed within a $20^\circ\times20^\circ$ region of interest (ROI) centered on the G140 radio filaments. Events with zenith angles greater than $90^\circ$ were excluded to reduce contamination from the Earth's limb, and the standard data quality filter $\tt (DATA\_QUAL > 0) \&\& (LAT\_CONFIG == 1)$ was applied. We performed a binned maximum-likelihood analysis \citep{mattox1996likelihood} using Fermitools v2.2.0 and Fermipy v1.1.6 \citep{2017ICRC...35..824W}. The initial source model included cataloged sources from the fourth \textit{Fermi}-LAT source catalog (4FGL-DR4; \citealt{Abdollahi2020a,2023arXiv230712546B}). The Galactic diffuse emission was modeled using \texttt{gll\_iem\_v07.fits}, while the isotropic background was described by \texttt{iso\_P8R3\_SOURCE\_V3\_v1.txt}. The test statistic was defined as ${\rm TS}=2(\ln\mathcal{L}_1-\ln\mathcal{L}_0)$, where $\mathcal{L}_1$ and $\mathcal{L}_0$ are the maximum likelihoods with and without the source, respectively. The spatial extension of a source was evaluated using the extension test statistic, where $\mathcal{L}_{\rm ext}$ and $\mathcal{L}_{\rm ps}$ are the maximum likelihoods under the extended-source and point-source hypotheses, respectively:
\begin{equation}
    {\rm TS}_{\rm ext} = 2(\ln\mathcal{L}_{\rm ext}
    - \ln\mathcal{L}_{\rm ps}).
    \label{eq:ts_ext}
\end{equation}

The spectral curvature was evaluated by comparing the maximum likelihoods of the LogPb and PL models, where $\mathcal{L}_{\rm LogPb}$ and $\mathcal{L}_{\rm PL}$ denote the maximum likelihoods of the corresponding spectral models:
\begin{equation}
    {\rm TS}_{\rm curve} =
    2(\ln\mathcal{L}_{\rm LogPb}
    - \ln\mathcal{L}_{\rm PL}).
    \label{eq:ts_curve}
\end{equation}

\begin{table}[!htbp]
\centering
\caption{\textbf{Spatial templates for SrcA and SrcB}}
\begin{tabular}{ccccc}
\hline \hline
Morphology($>$500MeV)  &R.A., Decl &Best$-$fit Extension (R$_{\rm 68}$)&$\Delta${TS}\\
\midrule
Model 1 (Two point-like sources)&$-$&$-$&0 \\
\hline
Model 2 (Single Disk)&$-$&$-$&155\\
\hline
Model 3 (2D Gaussian)&$-$&$-$&164\\
\hline
\multirow{2}*{Model 4 (Two Disk)}&SrcA: $51^{\circ}\!.915, 60^{\circ}\!.318$&$0^{\circ}\!.59 \pm0^{\circ}\!.10$&\multirow{2}*{221}\\
~&SrcB: $52^{\circ}\!.103, 58^{\circ}\!.329$&$0^{\circ}\!.65 \pm0^{\circ}\!.04$&~\\
\hline
\multirow{2}*{Model 5 (Two Gaussian)}&SrcA: $51^{\circ}\!.503, 60^{\circ}\!.921$&$0^{\circ}\!.64 \pm0^{\circ}\!.11$&\multirow{2}*{207}\\
~&SrcB: $52^{\circ}\!.083, 58^{\circ}\!.298$&$0^{\circ}\!.49 \pm0^{\circ}\!.05$&~\\
\hline
\hline
\end{tabular}
\label{tab:A1}
\\
\end{table}

\begin{table}[!htb]
\centering
\caption{Parameters of the best-fit spectral models in the energy range of 100 MeV - 1 TeV}
\begin{tabular}{ccccccccc}
\hline\hline
Source & $\Gamma_{1}$& $\Gamma_{2}$ & $\rm{E_{b}}$ & Photon flux & $\Delta${TS}$^{\,\,\text{a}}$\\
~      & $\alpha$            &     $\beta$   &  (GeV) & (ph cm$^{-2}$ s$^{-1}$) &~ \\
\hline
SrcA & 0.87$\pm$ 0.19 & 0.57 $\pm$ 0.06  &  3.4 $\pm$ 2.1    & (1.49 $\pm$ 0.28)$\times$10$^{-8}$ &38\\
SrcB & 1.8 $\pm$ 0.21 & 0.20 $\pm$ 0.05  & 2.6 $\pm$ 0.8  & (5.57 $\pm$ 0.33)$\times$10$^{-8}$&60 \\
\hline
{{\bf Notes.} $^{(a)}$ Compared with PL assumption.}
\end{tabular}
\label{tab:A2}
\end{table}

\clearpage
\IfFileExists{aasjournalv7.1.bst}{\bibliographystyle{aasjournalv7.1}}{\bibliographystyle{aasjournal}}
\bibliography{references}

@article{ackermann2011,
        author = {{Ackermann}, M. and others},
        title = {A Cocoon of Freshly Accelerated Cosmic Rays Detected by Fermi in the Cygnus Superbubble},
        journal = {Science}, 
        year = {2011}, 
        volume = {334}, 
        pages = {1103-1107}, 
        doi = {10.1126/science.1210311}
}

@article{aharonian2019,
        author = {{Aharonian}, F. and {Yang}, R. and {de O{\~n}a Wilhelmi}, E.},
        title = {Massive stars as major factories of Galactic cosmic rays},
        journal = {Nature Astronomy}, 
        year = {2019}, 
        volume = {3}, 
        pages = {561-567}, 
        doi = {10.1038/s41550-019-0724-0}
}

@article{taylor2003,
        author = {{Taylor}, A. R. and {Gibson}, S. J. and {Peracaula}, M. and others},
        title = {The Canadian Galactic Plane Survey},
        journal = {AJ}, 
        year = {2003}, 
        volume = {125}, 
        pages = {3145-3164}, 
        doi = {10.1086/375301}
}

@article{bolatto2013,
        author = {{Bolatto}, A. D. and {Wolfire}, M. and {Leroy}, A. K.},
        title = {The CO-to-H2 Conversion Factor},
        journal = {ARA\&A}, 
        year = {2013}, 
        volume = {51}, 
        pages = {207-268}, 
        doi = {10.1146/annurev-astro-082812-140944}
}

@article{kafexhiu2014,
        author = {{Kafexhiu}, E. and {Aharonian}, F. and {Taylor}, A. M. and {Vila}, G. S.},
        title = {Parametrization of gamma-ray production cross sections for pp interactions in a broad proton energy range from the kinematic threshold to PeV energies},
        journal = {Physical Review D}, 
        year = {2014}, 
        volume = {90}, 
        pages = {123014}, 
        doi = {10.1103/PhysRevD.90.123014}
}

@inproceedings{zabalza2015,
        author = {{Zabalza}, V.},
        title = {naima: a Python package for inference of relativistic particle energy distributions from observed nonthermal spectra},
        booktitle = {Proceedings of the 34th International Cosmic Ray Conference (ICRC2015)},
        year = {2015}, 
        volume = {34}, 
        pages = {922}, 
        eprint = {1509.03319}, 
        archivePrefix = {arXiv}
}

@ARTICLE{2019ApJS..240....9S,
       author = {{Su}, Yang and {Yang}, Ji and {Zhang}, Shaobo and {Gong}, Yan and {Wang}, Hongchi and {Zhou}, Xin and {Wang}, Min and {Chen}, Zhiwei and {Sun}, Yan and {Chen}, Xuepeng and {Xu}, Ye and {Jiang}, Zhibo},
        title = "{The Milky Way Imaging Scroll Painting (MWISP): Project Details and Initial Results from the Galactic Longitudes of 25.{\textdegree}8-49.{\textdegree}7}",
      journal = {\apjs},
         year = 2019,
        month = jan,
       volume = {240},
       number = {1},
          eid = {9},
        pages = {9},
          doi = {10.3847/1538-4365/aaf1c8},
archivePrefix = {arXiv},
       eprint = {1901.00285},
 primaryClass = {astro-ph.GA},
       adsurl = {https://ui.adsabs.harvard.edu/abs/2019ApJS..240....9S}
}

@ARTICLE{2014ApJ...783..130R,
       author = {{Reid}, M.~J. and {Menten}, K.~M. and {Brunthaler}, A. and {Zheng}, X.~W. and {Dame}, T.~M. and {Xu}, Y. and {Wu}, Y. and {Zhang}, B. and {Sanna}, A. and {Sato}, M. and {Hachisuka}, K. and {Choi}, Y.~K. and {Immer}, K. and {Moscadelli}, L. and {Rygl}, K.~L.~J. and {Bartkiewicz}, A.},
        title = "{Trigonometric Parallaxes of High Mass Star Forming Regions: The Structure and Kinematics of the Milky Way}",
      journal = {\apj},
         year = 2014,
        month = mar,
       volume = {783},
       number = {2},
          eid = {130},
        pages = {130},
          doi = {10.1088/0004-637X/783/2/130},
archivePrefix = {arXiv},
       eprint = {1401.5377},
 primaryClass = {astro-ph.GA},
       adsurl = {https://ui.adsabs.harvard.edu/abs/2014ApJ...783..130R}
}

@ARTICLE{2026ApJ..1003..100L,
       author = {{Li}, Yuan and {Giacinti}, Gwenael and {Liu}, Siming},
        title = "{Discovery of Diffuse {\ensuremath{\gamma}}-Ray Emission in the Vicinity of G172.8+1.5: An Old Supernova Remnant with Different Turbulence Properties}",
      journal = {\apj},
         year = 2026,
        month = may,
       volume = {1003},
       number = {1},
          eid = {100},
        pages = {100},
          doi = {10.3847/1538-4357/ae6447},
archivePrefix = {arXiv},
       eprint = {2510.01340},
 primaryClass = {astro-ph.HE},
       adsurl = {https://ui.adsabs.harvard.edu/abs/2026ApJ..1003..100L}
}

@ARTICLE{2025ApJ...990....9L,
       author = {{Li}, Yuan and {Giacinti}, Gwenael and {Liu}, Siming},
        title = "{Discovery of Diffuse {\ensuremath{\gamma}}-Ray Emission in the Vicinity of G213.0-0.6: Supernova Remnant versus the Massive Star-forming Region}",
      journal = {\apj},
         year = 2025,
        month = sep,
       volume = {990},
       number = {1},
          eid = {9},
        pages = {9},
          doi = {10.3847/1538-4357/adf209},
archivePrefix = {arXiv},
       eprint = {2506.18146},
 primaryClass = {astro-ph.HE},
       adsurl = {https://ui.adsabs.harvard.edu/abs/2025ApJ...990....9L}
}

@ARTICLE{2025NatCo..1610820L,
       author = {{Lemoine-Goumard}, Marianne and {H{\"a}rer}, Lucia and {Mohrmann}, Lars and {Bernet}, Romain and {Hinton}, Jim and {Peron}, Giada and {Reville}, Brian and {Tibaldo}, Luigi and {Vieu}, Thibault},
        title = "{A cosmic-ray loaded nascent outflow driven by a massive star cluster}",
      journal = {Nature Communications},
         year = 2025,
        month = dec,
       volume = {16},
       number = {1},
          eid = {10820},
        pages = {10820},
          doi = {10.1038/s41467-025-65592-4},
archivePrefix = {arXiv},
       eprint = {2607.15797},
 primaryClass = {astro-ph.HE},
       adsurl = {https://scixplorer.org/abs/2025NatCo..1610820L}
}

@ARTICLE{2024SciBu..69..449L,
       author = {{Lhaaso Collaboration}},
        title = "{An ultrahigh-energy {\ensuremath{\gamma}} -ray bubble powered by a super PeVatron}",
      journal = {Science Bulletin},
         year = 2024,
        month = feb,
       volume = {69},
       number = {4},
        pages = {449-457},
          doi = {10.1016/j.scib.2023.12.040},
archivePrefix = {arXiv},
       eprint = {2310.10100},
 primaryClass = {astro-ph.HE},
       adsurl = {https://scixplorer.org/abs/2024SciBu..69..449L}
}

@ARTICLE{2023MNRAS.523.4015B,
       author = {{Blasi}, Pasquale and {Morlino}, Giovanni},
        title = "{High-energy cosmic rays and gamma-rays from star clusters: the case of Cygnus OB2}",
      journal = {\mnras},
         year = 2023,
        month = aug,
       volume = {523},
       number = {3},
        pages = {4015-4028},
          doi = {10.1093/mnras/stad1662},
archivePrefix = {arXiv},
       eprint = {2306.03762},
 primaryClass = {astro-ph.HE},
       adsurl = {https://scixplorer.org/abs/2023MNRAS.523.4015B}
}

@ARTICLE{2010A&A...515A..64G,
       author = {{Gao}, X.~Y. and {Reich}, W. and {Han}, J.~L. and {Sun}, X.~H. and {Wielebinski}, R. and {Shi}, W.~B. and {Xiao}, L. and {Reich}, P. and {F{\"u}rst}, E. and {Chen}, M.~Z. and et al.},
        title = "{A Sino-German {\ensuremath{\lambda}}6 cm polarization survey of the Galactic plane. II. The region from 129{\textdegree} to 230{\textdegree} longitude}",
      journal = {\aap},
         year = 2010,
        month = jun,
       volume = {515},
          eid = {A64},
        pages = {A64},
          doi = {10.1051/0004-6361/200913793},
archivePrefix = {arXiv},
       eprint = {1004.4072},
 primaryClass = {astro-ph.GA},
       adsurl = {https://scixplorer.org/abs/2010A&A...515A..64G}
}

@ARTICLE{1965ApJS...12..163L,
       author = {{Lynds}, Beverly T.},
        title = "{Catalogue of Bright Nebulae.}",
      journal = {\apjs},
         year = 1965,
        month = aug,
       volume = {12},
        pages = {163},
          doi = {10.1086/190123},
       adsurl = {https://scixplorer.org/abs/1965ApJS...12..163L}
}

@ARTICLE{2017MNRAS.467.4631H,
       author = {{Hill}, A.~S. and {Landecker}, T.~L. and {Carretti}, E. and {Douglas}, K. and {Sun}, X.~H. and {Gaensler}, B.~M. and {Mao}, S.~A. and {McClure-Griffiths}, N.~M. and {Reich}, W. and {Wolleben}, M. and et al.},
        title = "{The Fan Region at 1.5 GHz - I. Polarized synchrotron emission extending beyond the Perseus Arm}",
      journal = {\mnras},
         year = 2017,
        month = jun,
       volume = {467},
       number = {4},
        pages = {4631-4646},
          doi = {10.1093/mnras/stx389},
archivePrefix = {arXiv},
       eprint = {1702.02200},
 primaryClass = {astro-ph.GA},
       adsurl = {https://scixplorer.org/abs/2017MNRAS.467.4631H}
}

@ARTICLE{1976A&AS...26..129B,
       author = {{Brouw}, W.~N. and {Spoelstra}, T.~A. Th.},
        title = "{Linear polarization of the galactic background at frequencies between 408 and 1411 MHz. Reductions.}",
      journal = {\aaps},
         year = 1976,
        month = oct,
       volume = {26},
        pages = {129},
       adsurl = {https://scixplorer.org/abs/1976A&AS...26..129B}
}

@ARTICLE{1967MNRAS.136..347B,
       author = {{Bingham}, R.~G. and {Shakeshaft}, J.~R.},
        title = "{Local structure of the galactic magnetic field}",
      journal = {\mnras},
         year = 1967,
        month = jan,
       volume = {136},
        pages = {347},
          doi = {10.1093/mnras/136.4.347},
       adsurl = {https://scixplorer.org/abs/1967MNRAS.136..347B}
}

@ARTICLE{Abdollahi2020a,
       author = {{Abdollahi}, S. and {Acero}, F. and {Ackermann}, M. and {Ajello}, M. and {Atwood}, W.~B. and {Axelsson}, M. and {Baldini}, L. and {Ballet}, J. and {Barbiellini}, G. and {Bastieri}, D. and {Becerra Gonzalez}, J. and {Bellazzini}, R. and {Berretta}, A. and {Bissaldi}, E. and {Blandford}, R.~D. and {Bloom}, E.~D. and {Bonino}, R. and {Bottacini}, E. and {Brandt}, T.~J. and {Bregeon}, J. and {Bruel}, P. and {Buehler}, R. and {Burnett}, T.~H. and {Buson}, S. and {Cameron}, R.~A. and {Caputo}, R. and {Caraveo}, P.~A. and {Casandjian}, J.~M. and {Castro}, D. and {Cavazzuti}, E. and {Charles}, E. and {Chaty}, S. and {Chen}, S. and {Cheung}, C.~C. and {Chiaro}, G. and {Ciprini}, S. and {Cohen-Tanugi}, J. and {Cominsky}, L.~R. and {Coronado-Bl{\'a}zquez}, J. and {Costantin}, D. and {Cuoco}, A. and {Cutini}, S. and {D'Ammando}, F. and {DeKlotz}, M. and {de la Torre Luque}, P. and {de Palma}, F. and {Desai}, A. and {Digel}, S.~W. and {Di Lalla}, N. and {Di Mauro}, M. and {Di Venere}, L. and {Dom{\'\i}nguez}, A. and {Dumora}, D. and {Fana Dirirsa}, F. and {Fegan}, S.~J. and {Ferrara}, E.~C. and {Franckowiak}, A. and {Fukazawa}, Y. and {Funk}, S. and {Fusco}, P. and {Gargano}, F. and {Gasparrini}, D. and {Giglietto}, N. and {Giommi}, P. and {Giordano}, F. and {Giroletti}, M. and {Glanzman}, T. and {Green}, D. and {Grenier}, I.~A. and {Griffin}, S. and {Grondin}, M. -H. and {Grove}, J.~E. and {Guiriec}, S. and {Harding}, A.~K. and {Hayashi}, K. and {Hays}, E. and {Hewitt}, J.~W. and {Horan}, D. and {J{\'o}hannesson}, G. and {Johnson}, T.~J. and {Kamae}, T. and {Kerr}, M. and {Kocevski}, D. and {Kovac'evic'}, M. and {Kuss}, M. and {Landriu}, D. and {Larsson}, S. and {Latronico}, L. and {Lemoine-Goumard}, M. and {Li}, J. and {Liodakis}, I. and {Longo}, F. and {Loparco}, F. and {Lott}, B. and {Lovellette}, M.~N. and {Lubrano}, P. and {Madejski}, G.~M. and {Maldera}, S. and {Malyshev}, D. and {Manfreda}, A. and {Marchesini}, E.~J. and {Marcotulli}, L. and {Mart{\'\i}-Devesa}, G. and {Martin}, P. and {Massaro}, F. and {Mazziotta}, M.~N. and {McEnery}, J.~E. and {Mereu}, I. and {Meyer}, M. and {Michelson}, P.~F. and {Mirabal}, N. and {Mizuno}, T. and {Monzani}, M.~E. and {Morselli}, A. and {Moskalenko}, I.~V. and {Negro}, M. and {Nuss}, E. and {Ojha}, R. and {Omodei}, N. and {Orienti}, M. and {Orlando}, E. and {Ormes}, J.~F. and {Palatiello}, M. and {Paliya}, V.~S. and {Paneque}, D. and {Pei}, Z. and {Pe{\~n}a-Herazo}, H. and {Perkins}, J.~S. and {Persic}, M. and {Pesce-Rollins}, M. and {Petrosian}, V. and {Petrov}, L. and {Piron}, F. and {Poon}, H. and {Porter}, T.~A. and {Principe}, G. and {Rain{\`o}}, S. and {Rando}, R. and {Razzano}, M. and {Razzaque}, S. and {Reimer}, A. and {Reimer}, O. and {Remy}, Q. and {Reposeur}, T. and {Romani}, R.~W. and {Saz Parkinson}, P.~M. and {Schinzel}, F.~K. and {Serini}, D. and {Sgr{\`o}}, C. and {Siskind}, E.~J. and {Smith}, D.~A. and {Spandre}, G. and {Spinelli}, P. and {Strong}, A.~W. and {Suson}, D.~J. and {Tajima}, H. and {Takahashi}, M.~N. and {Tak}, D. and {Thayer}, J.~B. and {Thompson}, D.~J. and {Tibaldo}, L. and {Torres}, D.~F. and {Torresi}, E. and {Valverde}, J. and {Van Klaveren}, B. and {van Zyl}, P. and {Wood}, K. and {Yassine}, M. and {Zaharijas}, G.},
        title = "{Fermi Large Area Telescope Fourth Source Catalog}",
      journal = {\apjs},
         year = 2020,
        month = mar,
       volume = {247},
       number = {1},
          eid = {33},
        pages = {33},
          doi = {10.3847/1538-4365/ab6bcb},
archivePrefix = {arXiv},
       eprint = {1902.10045},
 primaryClass = {astro-ph.HE},
       adsurl = {https://ui.adsabs.harvard.edu/abs/2020ApJS..247...33A}
}

@ARTICLE{2023arXiv230712546B,
       author = {{Ballet}, J. and {Bruel}, P. and {Burnett}, T.~H. and {Lott}, B. and {The Fermi-LAT collaboration}},
        title = "{Fermi Large Area Telescope Fourth Source Catalog Data Release 4 (4FGL-DR4)}",
      journal = {arXiv e-prints},
         year = 2023,
        month = jul,
          eid = {arXiv:2307.12546},
        pages = {arXiv:2307.12546},
          doi = {10.48550/arXiv.2307.12546},
archivePrefix = {arXiv},
       eprint = {2307.12546},
 primaryClass = {astro-ph.HE},
       adsurl = {https://ui.adsabs.harvard.edu/abs/2023arXiv230712546B}
}

@ARTICLE{mattox1996likelihood,
       author = {{Mattox}, J.~R. and {Bertsch}, D.~L. and {Chiang}, J. and {Dingus}, B.~L. and {Digel}, S.~W. and {Esposito}, J.~A. and {Fierro}, J.~M. and {Hartman}, R.~C. and {Hunter}, S.~D. and {Kanbach}, G. and {Kniffen}, D.~A. and {Lin}, Y.~C. and {Macomb}, D.~J. and {Mayer-Hasselwander}, H.~A. and {Michelson}, P.~F. and {von Montigny}, C. and {Mukherjee}, R. and {Nolan}, P.~L. and {Ramanamurthy}, P.~V. and {Schneid}, E. and {Sreekumar}, P. and {Thompson}, D.~J. and {Willis}, T.~D.},
        title = "{The Likelihood Analysis of EGRET Data}",
      journal = {\apj},
         year = 1996,
        month = apr,
       volume = {461},
        pages = {396},
          doi = {10.1086/177068},
       adsurl = {https://ui.adsabs.harvard.edu/abs/1996ApJ...461..396M}
}

@INPROCEEDINGS{2017ICRC...35..824W,
       author = {{Wood}, M. and {Caputo}, R. and {Charles}, E. and {Di Mauro}, M. and {Magill}, J. and {Perkins}, J.~S. and {Fermi-LAT Collaboration}},
        title = "{Fermipy: An open-source Python package for analysis of Fermi-LAT Data}",
    booktitle = {35th International Cosmic Ray Conference (ICRC2017)},
         year = 2017,
       series = {International Cosmic Ray Conference},
       volume = {301},
        month = jan,
          eid = {824},
        pages = {824},
archivePrefix = {arXiv},
       eprint = {1707.09551},
 primaryClass = {astro-ph.IM},
       adsurl = {https://ui.adsabs.harvard.edu/abs/2017ICRC...35..824W}
}

@ARTICLE{malkov2001,
       author = {{Malkov}, M.~A. and {Drury}, L. O'C.},
        title = "{Nonlinear theory of diffusive acceleration of particles by shock waves}",
      journal = {Reports on Progress in Physics},
         year = 2001,
        month = apr,
       volume = {64},
       number = {4},
        pages = {429-481},
          doi = {10.1088/0034-4885/64/4/201},
       adsurl = {https://ui.adsabs.harvard.edu/abs/2001RPPh...64..429M}
}

@ARTICLE{2019NatAs...3..561A,
       author = {{Aharonian}, Felix and {Yang}, Ruizhi and {de O{\~n}a Wilhelmi}, Emma},
        title = "{Massive stars as major factories of Galactic cosmic rays}",
      journal = {Nature Astronomy},
         year = 2019,
        month = mar,
       volume = {3},
        pages = {561-567},
          doi = {10.1038/s41550-019-0724-0},
archivePrefix = {arXiv},
       eprint = {1804.02331},
 primaryClass = {astro-ph.HE},
       adsurl = {https://ui.adsabs.harvard.edu/abs/2019NatAs...3..561A}
}

@ARTICLE{1949bohm,
       author = {Bohm, D},
       title  = "{The Characteristics of Electrical Discharge in Magnetic Fields}",
       journal = {(McGraw-Hill, New York)},
       year   = 1949,
}

@ARTICLE{2023ApJ...953..100L,
       author = {{Li}, Yuan and {Liu}, Siming and {He}, Yu},
        title = "{The Nature of {\ensuremath{\gamma}}-Ray Emission from HESS J1912+101}",
      journal = {\apj},
         year = 2023,
        month = aug,
       volume = {953},
       number = {1},
          eid = {100},
        pages = {100},
          doi = {10.3847/1538-4357/ace344},
       adsurl = {https://ui.adsabs.harvard.edu/abs/2023ApJ...953..100L}
}

@ARTICLE{2024A&A...689A.257L,
       author = {{Li}, Yuan and {Liu}, Siming and {Giacinti}, Gwenael},
        title = "{Evidence for hybrid gamma-ray emission from the supernova remnant G150.3+4.5}",
      journal = {\aap},
         year = 2024,
        month = sep,
       volume = {689},
          eid = {A257},
        pages = {A257},
          doi = {10.1051/0004-6361/202348873},
archivePrefix = {arXiv},
       eprint = {2408.09141},
 primaryClass = {astro-ph.HE},
       adsurl = {https://ui.adsabs.harvard.edu/abs/2024A&A...689A.257L}
}

@ARTICLE{2023ApJ...945...21L,
       author = {{Li}, Yuan and {Xin}, Yuliang and {Liu}, Siming and {He}, Yu},
        title = "{Advanced {\ensuremath{\gamma}}-Ray Emission Studies of G15.4+0.1 with Fermi-LAT: Evidence of Escaping Cosmic Rays Interacting with Surrounding Molecular Clouds}",
      journal = {\apj},
         year = 2023,
        month = mar,
       volume = {945},
       number = {1},
          eid = {21},
        pages = {21},
          doi = {10.3847/1538-4357/acb81d},
       adsurl = {https://ui.adsabs.harvard.edu/abs/2023ApJ...945...21L}
}

@ARTICLE{2007ARNPS..57..285S,
       author = {{Strong}, Andrew W. and {Moskalenko}, Igor V. and {Ptuskin}, Vladimir S.},
        title = "{Cosmic-Ray Propagation and Interactions in the Galaxy}",
      journal = {Annual Review of Nuclear and Particle Science},
         year = 2007,
        month = nov,
       volume = {57},
       number = {1},
        pages = {285-327},
          doi = {10.1146/annurev.nucl.57.090506.123011},
archivePrefix = {arXiv},
       eprint = {astro-ph/0701517},
 primaryClass = {astro-ph},
       adsurl = {https://scixplorer.org/abs/2007ARNPS..57..285S}
}

@ARTICLE{2017Sci...358..911A,
       author = {{Abeysekara}, A.~U. and {Albert}, A. and {Alfaro}, R. and {Alvarez}, C. and {{\'A}lvarez}, J.~D. and {Arceo}, R. and {Arteaga-Vel{\'a}zquez}, J.~C. and {Avila Rojas}, D. and {Ayala Solares}, H.~A. and {Barber}, A.~S. and et al.},
        title = "{Extended gamma-ray sources around pulsars constrain the origin of the positron flux at Earth}",
      journal = {Science},
         year = 2017,
        month = nov,
       volume = {358},
       number = {6365},
        pages = {911-914},
          doi = {10.1126/science.aan4880},
archivePrefix = {arXiv},
       eprint = {1711.06223},
 primaryClass = {astro-ph.HE},
       adsurl = {https://scixplorer.org/abs/2017Sci...358..911A}
}

@ARTICLE{2023A&A...671A..47A,
       author = {{Astiasarain}, X. and {Tibaldo}, L. and {Martin}, P. and {Kn{\"o}dlseder}, J. and {Remy}, Q.},
        title = "{Multiple emission components in the Cygnus cocoon detected from Fermi-LAT observations}",
      journal = {\aap},
         year = 2023,
        month = mar,
       volume = {671},
          eid = {A47},
        pages = {A47},
          doi = {10.1051/0004-6361/202245573},
archivePrefix = {arXiv},
       eprint = {2301.04504},
 primaryClass = {astro-ph.HE},
       adsurl = {https://scixplorer.org/abs/2023A&A...671A..47A}
}

@ARTICLE{1975MNRAS.172..557S,
       author = {{Skilling}, J.},
        title = "{Cosmic ray streaming - I. Effect of Alfv{\'e}n waves on particles.}",
      journal = {\mnras},
         year = 1975,
        month = sep,
       volume = {172},
        pages = {557-566},
          doi = {10.1093/mnras/172.3.557},
       adsurl = {https://scixplorer.org/abs/1975MNRAS.172..557S}
}

@ARTICLE{1979A&A....71...59T,
       author = {{Tenorio-Tagle}, G.},
        title = "{The gas dynamics of H II regions. I. The champagne model.}",
      journal = {\aap},
         year = 1979,
        month = jan,
       volume = {71},
        pages = {59-65},
       adsurl = {https://scixplorer.org/abs/1979A&A....71...59T}
}

@ARTICLE{1979ApJ...233...85B,
       author = {{Bodenheimer}, P. and {Tenorio-Tagle}, G. and {Yorke}, H.~W.},
        title = "{The gas dynamics of H II regions. II. Two-dimensional axisymmetric calculations.}",
      journal = {\apj},
         year = 1979,
        month = oct,
       volume = {233},
        pages = {85-96},
          doi = {10.1086/157368},
       adsurl = {https://scixplorer.org/abs/1979ApJ...233...85B}
}

@ARTICLE{2013MNRAS.431.1337R,
       author = {{Rogers}, H. and {Pittard}, J.~M.},
        title = "{Feedback from winds and supernovae in massive stellar clusters - I. Hydrodynamics}",
      journal = {\mnras},
         year = 2013,
        month = may,
       volume = {431},
       number = {2},
        pages = {1337-1351},
          doi = {10.1093/mnras/stt255},
archivePrefix = {arXiv},
       eprint = {1302.2443},
 primaryClass = {astro-ph.SR},
       adsurl = {https://scixplorer.org/abs/2013MNRAS.431.1337R}
}

@ARTICLE{2021LRCA....7....2H,
       author = {{Hanasz}, Micha{\l} and {Strong}, Andrew W. and {Girichidis}, Philipp},
        title = "{Simulations of cosmic ray propagation}",
      journal = {Living Reviews in Computational Astrophysics},
         year = 2021,
        month = dec,
       volume = {7},
       number = {1},
          eid = {2},
        pages = {2},
          doi = {10.1007/s41115-021-00011-1},
archivePrefix = {arXiv},
       eprint = {2106.08426},
 primaryClass = {astro-ph.HE},
       adsurl = {https://scixplorer.org/abs/2021LRCA....7....2H}
}

@ARTICLE{2024ApJ...976...98P,
       author = {{Pandey}, Paarmita and {Lopez}, Laura A. and {Rosen}, Anna L. and {Thompson}, Todd A. and {Linden}, Tim and {Blackstone}, Ian},
        title = "{Constraining the Diffusion Coefficient and Cosmic-Ray Acceleration Efficiency Using Gamma-Ray Emission from the Star-forming Region RCW 38}",
      journal = {\apj},
         year = 2024,
        month = nov,
       volume = {976},
       number = {1},
          eid = {98},
        pages = {98},
          doi = {10.3847/1538-4357/ad83bc},
archivePrefix = {arXiv},
       eprint = {2404.19001},
 primaryClass = {astro-ph.HE},
       adsurl = {https://scixplorer.org/abs/2024ApJ...976...98P}
}

@ARTICLE{2024MNRAS.532.2006W,
       author = {{Wu}, Qi-Hang and {Sun}, Xiao-Na and {Yang}, Rui-Zhi and {Ge}, Ting-Ting and {Liang}, Yun-Feng and {Liang}, En-Wei},
        title = "{Extended GeV {\ensuremath{\gamma}}-ray emission around the massive star forming region of the W3 complex}",
      journal = {\mnras},
         year = 2024,
        month = aug,
       volume = {532},
       number = {2},
        pages = {2006-2015},
          doi = {10.1093/mnras/stae1585},
archivePrefix = {arXiv},
       eprint = {2406.19034},
 primaryClass = {astro-ph.HE},
       adsurl = {https://scixplorer.org/abs/2024MNRAS.532.2006W}
}

@ARTICLE{helene1983,
       author = {{Helene}, O.},
        title = "{Upper limit of peak area}",
      journal = {Nuclear Instruments and Methods in Physics Research},
         year = 1983,
        month = jul,
       volume = {212},
       number = {1-3},
        pages = {319-322},
          doi = {10.1016/0167-5087(83)90709-3},
       adsurl = {https://ui.adsabs.harvard.edu/abs/1983NIMPR.212..319H}
}

@ARTICLE{2016MNRAS.460.4135P,
       author = {{Porth}, O. and {Vorster}, M.~J. and {Lyutikov}, M. and {Engelbrecht}, N.~E.},
        title = "{Diffusion in pulsar wind nebulae: an investigation using magnetohydrodynamic and particle transport models}",
      journal = {\mnras},
         year = 2016,
        month = aug,
       volume = {460},
       number = {4},
        pages = {4135-4149},
          doi = {10.1093/mnras/stw1152},
archivePrefix = {arXiv},
       eprint = {1604.03352},
 primaryClass = {astro-ph.HE},
       adsurl = {https://scixplorer.org/abs/2016MNRAS.460.4135P}
}

@ARTICLE{2013A&ARv..21...70B,
       author = {{Blasi}, Pasquale},
        title = "{The origin of galactic cosmic rays}",
      journal = {\aapr},
         year = 2013,
        month = nov,
       volume = {21},
          eid = {70},
        pages = {70},
          doi = {10.1007/s00159-013-0070-7},
archivePrefix = {arXiv},
       eprint = {1311.7346},
 primaryClass = {astro-ph.HE},
       adsurl = {https://ui.adsabs.harvard.edu/abs/2013A&ARv..21...70B}
}

@ARTICLE{2021MNRAS.504.6096M,
       author = {{Morlino}, G. and {Blasi}, P. and {Peretti}, E. and {Cristofari}, P.},
        title = "{Particle acceleration in winds of star clusters}",
      journal = {\mnras},
         year = 2021,
        month = jul,
       volume = {504},
       number = {4},
        pages = {6096-6105},
          doi = {10.1093/mnras/stab690},
archivePrefix = {arXiv},
       eprint = {2102.09217},
 primaryClass = {astro-ph.HE},
       adsurl = {https://scixplorer.org/abs/2021MNRAS.504.6096M}
}

@ARTICLE{2014A&ARv..22...77B,
       author = {{Bykov}, Andrei M.},
        title = "{Nonthermal particles and photons in starburst regions and superbubbles}",
      journal = {\aapr},
         year = 2014,
        month = nov,
       volume = {22},
          eid = {77},
        pages = {77},
          doi = {10.1007/s00159-014-0077-8},
archivePrefix = {arXiv},
       eprint = {1511.04608},
 primaryClass = {astro-ph.HE},
       adsurl = {https://scixplorer.org/abs/2014A&ARv..22...77B}
}

@ARTICLE{2019A&A...621A.116H,
       author = {{H.~E.~S.~S. Collaboration} and {Abdalla}, H. and {Aharonian}, F. and {Ait Benkhali}, F. and {Ang{\"u}ner}, E.~O. and {Arakawa}, M. and {Arcaro}, C. and {Armand}, C. and {Arrieta}, M. and {Backes}, M. and et al.},
        title = "{Particle transport within the pulsar wind nebula HESS J1825-137}",
      journal = {\aap},
         year = 2019,
        month = jan,
       volume = {621},
          eid = {A116},
        pages = {A116},
          doi = {10.1051/0004-6361/201834335},
archivePrefix = {arXiv},
       eprint = {1810.12676},
 primaryClass = {astro-ph.HE},
       adsurl = {https://scixplorer.org/abs/2019A&A...621A.116H}
}

@article{Marchal2019,
  author = {Marchal, A. and Miville-Desch{\^e}nes, M.-A. and Orieux, F. and Gac, N. and Soussen, C. and Lesot, M.-J. and Revault d'Allonnes, A. and Salom{\'e}, Q.},
  title = {{ROHSA}: Regularized Optimization for Hyper-Spectral Analysis. Application to phase separation of 21 cm data},
  journal = {Astronomy \& Astrophysics},
  year = {2019},
  volume = {626},
  pages = {A101},
  doi = {10.1051/0004-6361/201935335},
  eprint = {1905.00658},
  archivePrefix = {arXiv}
}

@ARTICLE{2026ApJ..1005L..71T,
       author = {{Tang}, Ningyu and {Liu}, Jiahao and {Li}, Di and {Yang}, Ruizhi and {Bisbas}, Thomas G. and {Liu}, Bing and {Kr{\v{c}}o}, Marko and {Goldsmith}, Paul and {Caselli}, Paola and {Jiao}, Sihan and et al.},
        title = "{Star Formation Drives Production of Low-energy Cosmic Rays}",
      journal = {\apjl},
         year = 2026,
        month = jul,
       volume = {1005},
       number = {2},
          eid = {L71},
        pages = {L71},
          doi = {10.3847/2041-8213/ae8010},
archivePrefix = {arXiv},
       eprint = {2606.09651},
 primaryClass = {astro-ph.GA},
       adsurl = {https://scixplorer.org/abs/2026ApJ..1005L..71T}
}

@ARTICLE{2003ApJ...585..823L,
       author = {{Li}, D. and {Goldsmith}, P.~F.},
        title = "{H I Narrow Self-Absorption in Dark Clouds}",
      journal = {\apj},
         year = 2003,
        month = mar,
       volume = {585},
       number = {2},
        pages = {823-839},
          doi = {10.1086/346227},
archivePrefix = {arXiv},
       eprint = {astro-ph/0206396},
 primaryClass = {astro-ph},
       adsurl = {https://scixplorer.org/abs/2003ApJ...585..823L}
}

\end{document}